\documentclass[journal=jacsat,manuscript=article]{achemso}
\SectionNumbersOn

\usepackage[version=3]{mhchem} 
\usepackage{hyperref} 
\usepackage{siunitx}
\usepackage{chemformula}

\usepackage{xr-hyper}
\usepackage{hyperref}

\author{Isabelle Block}
\affiliation{Department of Precision and Microsystems Engineering, Delft University of Technology, Mekelweg 2, 2628 CD, Delft, The Netherlands}
\altaffiliation{These authors contributed equally to this work.}
\author{Daria Orekhova}
\affiliation{Department of Precision and Microsystems Engineering, Delft University of Technology, Mekelweg 2, 2628 CD, Delft, The Netherlands}
\altaffiliation{These authors contributed equally to this work.}
\author{Lucas Norder}
\affiliation{Department of Precision and Microsystems Engineering, Delft University of Technology, Mekelweg 2, 2628 CD, Delft, The Netherlands}
\altaffiliation{These authors contributed equally to this work.}

\author{Kenji Watanabe}
\affiliation{National Institute for Materials Science, 1-1 Namiki, Tsukuba, Ibaraki 305-0044 Japan}
\author{Takashi Taniguchi}
\affiliation{National Institute for Materials Science, 1-1 Namiki, Tsukuba, Ibaraki 305-0044 Japan}
\author{Richard A. Norte}
\affiliation{Department of Precision and Microsystems Engineering, Delft University of Technology, Mekelweg 2, 2628 CD, Delft, The Netherlands}
\email{r.a.norte@tudelft.nl}
\author{Sabina~Caneva}
\affiliation{Department of Precision and Microsystems Engineering, Delft University of Technology, Mekelweg 2, 2628 CD, Delft, The Netherlands}
\email{s.caneva@tudelft.nl}

\title[Enhanced Fluorescence using 2D hBN-Photonic Crystals]
  {Enhanced Fluorescence using 2D hBN-Photonic Crystals for Single-Molecule Detection
}

\abbreviations{IR,NMR,UV}

\begin{document}

\begin{tocentry}

\includegraphics{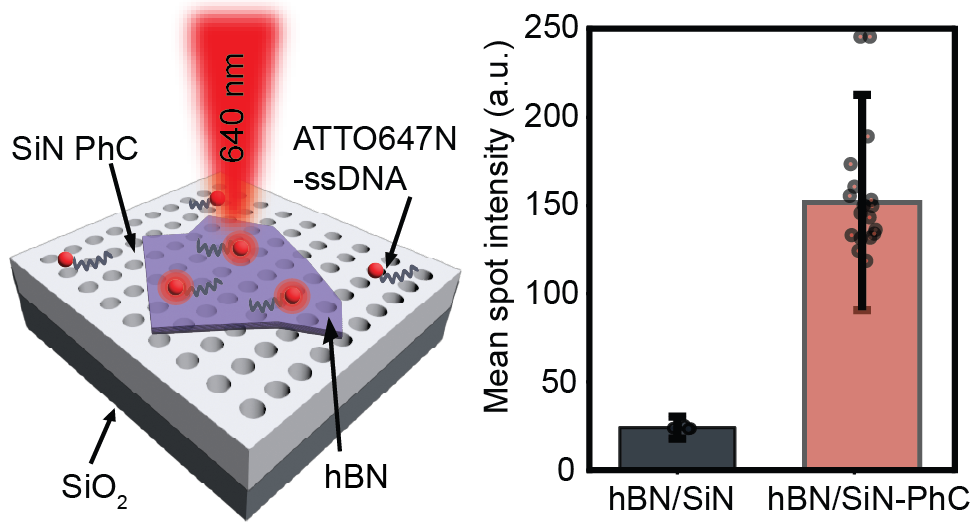}

\end{tocentry}

\begin{abstract}
Single-molecule fluorescence imaging is a powerful approach to investigate molecular interactions and dynamics at the individual molecule level. Nanometer-scale localization precision  and tracking typically demand high photon budgets, which can be increased through engineered light-matter interactions in photonic nanostructures. Here, we demonstrate a hybrid photonic platform that integrates a
photonic crystal (PhC) with a hexagonal boron nitride (hBN) overlayer to achieve fluorescence enhancements of individual biomolecules in aqueous buffer. In this hybrid nanostructure, the PhC concentrates the excitation field, while the hBN overlayer provides an ultraflat, non-fluorescent and non-quenching surface to which DNA molecules readily adsorb without losing their lateral mobility. Using a combination of rigorous coupled-wave analysis (RCWA) simulations and single-molecule fluorescence imaging, we demonstrate fluorescence enhancements of 3–6-fold, and up to 10-fold on individual flakes, for ATTO647N-labeled single-stranded DNA compared to the bare silicon nitride substrates without PhC. The platform enables highly parallel, large-area studies of single-molecule nanodynamics with enhanced fluorescence signal, offering detailed insights into molecular behavior at the nanoscale.
\end{abstract}

\section*{Introduction}

Continued advances in fluorescence microscopy have enabled the observation of biological components and processes down to the single-molecule level, which has become essential to detect low abundance molecules, molecular variability and transient events that are otherwise lost in ensemble-averaging measurements. \cite{shin_analytical_2025, danial_super-resolution_2025, moerner_single-molecule_2015} Fluorescence imaging requires tagging biomolecules with optically-active reporters, which can consist of organic dyes, quantum dots, luminescent crystals or fluorescent proteins \cite{resch-genger_quantum_2008, SchirripaSpagnolo2022}. Due to their small size, large range of emission wavelengths and well known attachment chemistries to biomolecules including DNA, proteins and lipids, fluorophores have found widespread use in bioimaging.\cite{Zhao2026,Grimm2022} Another crucial parameter is the quantum yield, which quantifies the efficiency of the conversion of absorbed photons into emitted photons. \cite{wurth_relative_2013} The low quantum yield of some commonly used fluorophores, such as Cy5 \cite{Fan2024CyanineEnvironment}, result in weak fluorescence emission, which makes their detection and quantification challenging. A further risk is photobleaching of fluorophores and damage to biological specimen by high intensity lasers, which are typically used to obtain high signal to noise ratios. There is, therefore, a clear need to enhance the fluorescence of these labels without resorting to higher laser fluences.

Various techniques have been explored to achieve this enhancement, including the integration of fluorophores within or on the surfaces of functionalized nanoparticles \cite{menendez-miranda_determination_2016}, leveraging metal-enhanced fluorescence by positioning fluorophores at controlled distances from metal surfaces \cite{semeniak_plasmonic_2023, zijlstra_optical_2012, mathias_employing_2009} or within plasmonic nanogaps. \cite{chikkaraddy_single-molecule_2016} However, for the latter, the strongly distance-dependent optical coupling effects demand precise control over the fluorophore position relative to the plasmonic nanostructure. For example, in plasmonic enhancement schemes using gold nanoparticles, quenching is dominant if the distance between the fluorophore and the gold is $<$ 5 nm. \cite{aslan_metal-enhanced_2005}. In contrast, at distances $\geq$ 5 nm, the enhancement efficiency increases until a specific distance (set by the metal composition, nanoparticle size and geometry, dielectric environment, excitation wavelength and spectral properties of the fluorophore) after which it decays exponentially. \cite{acuna_distance_2012} Achieving precise control over these nanoscale distances presents a technological challenge, especially when investigating freely-diffusing molecules that stochastically bind to a sensor. 

An alternative approach uses spatially controlled optical fields generated by photonic crystals (PhCs). \cite{mathias_employing_2009, pokhriyal_coupled_2014, eftekhari_anomalous_2015, occhicone_enhanced_2023, ganesh_enhanced_2007, kaji_fabrication_2011}
By choosing a periodic geometry in which light of a target wavelength interferes constructively or destructively, PhCs can be engineered for high reflection, high transmission, or modes with strongly localized electric fields. \cite{joannopoulos_photonic_2008}
These structures are therefore routinely used in sensor design, \cite{beheiry_sensitivity_2010, dorfner_photonic_2009} in fibers for telecommunications \cite{skorobogatiy_fundamentals_2008} and potentially also as light sails. \cite{norder_pentagonal_2025}
In the periodically patterned membranes of PhC slabs, incident light can couple into guided-mode resonances that propagate in the plane of the membrane and leak back out, producing enhanced near-fields across the entire patterned area.
Applications of PhCs in biology and biophysics are now emerging: these nanostructures can enhance the fluorescence signal of emitters via enhanced excitation and/or emission, as well as control the fluorescence resonance energy transfer (FRET) between two fluorophres. \cite{yuan_unleashing_2024}
Introducing a defect into the lattice, e.g.\ a missing hole in a 2D PhC, instead creates a photonic crystal cavity (PCC), which confines light more strongly but only within a very narrow hotspot. \cite{Minkov2014PhotonicCrystal}
This approach is not well suited for massively parallel molecular imaging, because molecules diffusing beyond the enhanced region no longer benefit from the signal enhancement. \cite{asano_iterative_2019, kim_design_2018}

For bioimaging and biosensing applications with PhCs, the integration and performance of the structure is typically constrained by the challenge to deliver and localize the analytes of interest in the regions of enhanced electric fields. Fluorophores or quantum dots are typically either directly incorporated into the PhC structure or anchored on top of it. \cite{eftekhari_anomalous_2015,occhicone_enhanced_2023, wang_highly_2016,Xiong2022}.

Fluorophores located at high field regions can experience enhanced excitation and/or emission. However, in the absence of surface tethering, their deterministic positioning is not trivial, especially in liquid environments where biomolecules of interest freely diffuses in the bulk solution. This practically means that in a PhC, biomolecules can diffuse in and out of the PhC cavities, decreasing the observation time for single molecules and leading to intensity variations due to the varying proximity to PhC hotspots. 
Previous nanophotonic approaches have demonstrated fluorescence enhancement of organic fluorophores, but their application to freely diffusing molecules was often limited by short residence times within the enhanced optical volume.\cite{Patra2020} Additionally, surface-based photonic nanostructures can suffer from nonspecific fluorophore adsorption. This limitation is overcome by chemically modifying the PhC surface with attachment groups that specifically bind the analyte of interest, while passivating other areas to prevent non-specific binding to the surface \cite{ganesh_enhanced_2007, kaji_fabrication_2011,Huang2011}. While this approach is suitable for single-molecule detection, it is more limited when studying single-molecule interactions. This requires lateral mobility combined with the precise positioning in order to detect molecular affinity and in-plane conformational changes.

Hexagonal boron nitride (hBN) is emerging as a promising 2D material to which single-stranded DNA (ssDNA) readily binds due to $\pi-\pi$ stacking, van der Waals and hydrophobic interactions, while retaining their in-plane mobility.\cite{Shin2025DNA} A crystal of pristine hBN exhibits an atomically smooth surface that is free of dangling bonds. Due to its wide band gap ($\sim$6 eV), it is transparent in the visible range and, in contrast to other 2D materials such as graphene and transition metal dichalcogenides, it does not quench fluorescence of nearby emitters.\cite{harikrishnan_chapter_2024, ronceray_liquid-activated_2023, yang_hexagonal_2024, lan_phase-dependent_2018} The weak van der Waals forces between its layers allow exfoliation of hBN flakes of varying thicknesses, down to a single atomic layer, with typically tens of micrometers in lateral dimension. \cite{harikrishnan_chapter_2024} These characteristics make it highly suited for single-molecule fluorescence studies by offering large areas of uniform thickness for imaging of hundreds of molecules simultaneously. 
Therefore, measurements on hBN surfaces enable the collection of statistically significant datasets on molecular mobility and dynamics with single-molecule resolution. 

hBN has previously been used to form PhCs and PCCs, where the emission of quantum emitters within the 2D hBN itself was modulated. \cite{froch_coupling_2020, fong_self-aligned_2024, froch_purcell_2021} The limitation of this approach for biomolecule studies is the roughening of the surface due to the fabrication process, potential contamination and introduction of emitters spectrally overlapping with the fluorophore emission wavelength. Furthermore, previous studies were performed under dry conditions, whereas biomolecular studies are typically conducted in aqueous environments where the optical properties, photostability, and surface interactions differ significantly. 

In this work, we present a platform that improves the detection of individual fluorescently labelled ATTO647N-ssDNA molecules in aqueous buffer through enhanced light-matter interactions in a hybrid hBN/SiN-PhC device. Using Rigorous Coupled Wave Analysis (RCWA) simulations, we design a silicon nitride (SiN) PhC slab whose guided-mode resonance maximizes the 640 nm excitation field at the surface of sub-100 nm hBN overlayers. For ssDNA non-covalently adsorbed on the hBN, we experimentally demonstrate mean fluorescence enhancements of 6-fold in confocal microscopy and 3-fold in wide-field microscopy, reaching up to 10-fold and 4-fold, respectively, on individual flakes. Unlike cavity-based designs, which enhance fluorescence only within a narrow hotspot, the guided-mode resonance enhances the field across the entire patterned area (here 123 × 123$\,\text{µm$^2$}$), thereby minimizing the excursions of biomolecules into enhancement-free regimes. Combined with hBN flakes spanning hundreds of square micrometres, this allows hundreds of molecules to be probed in parallel. Additionally, the hBN surface keeps the biomolecules in the focal plane while preserving their lateral mobility, and the optically transparent stack is compatible with standard fluorescence microscopes. This makes the platform well suited for real-time, single-molecule imaging of molecular dynamics and interactions under physiological conditions, and a promising building block for on-chip optofluidic biosensing.

\section*{Results and Discussion}

The PhC nanoholes provide a periodically varying refractive index that enables precise control over the propagation of light. The incident light impinging on the PhC surface couples to an in-plane mode, which has an evanescence field outside of the material. At resonance, this leads to enhancement of the electric field on and near the surface of the PhC. We design the PhC to enhance the excitation of ATTO647N fluorophores on the hBN surface and are therefore interested mainly in maximizing the electric field. 

\begin{figure}[H]
    \centering
    \includegraphics[width=\linewidth]{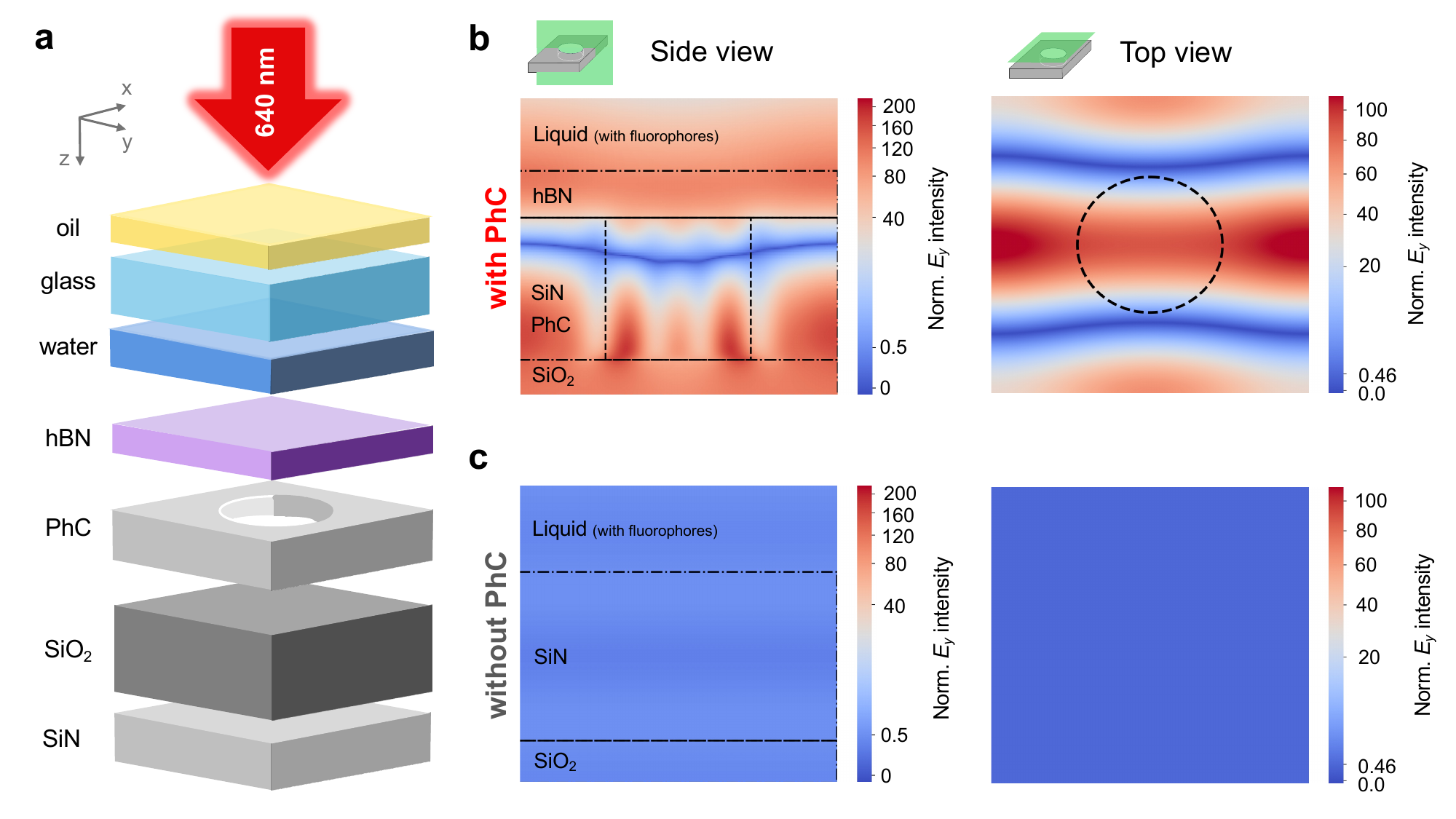}
    \caption{\textbf{a.} Side view schematic of the multilayer hBN/SiN-PhC unit cell. The incident light ($\lambda$ = 640 nm) impinges from the top and first passes through the oil/glass/water layers, which represent realistic conditions in the upright confocal and inverted epifluorescence microscopes used. The two SiN layers originate from the LPCVD process, which deposits material on both sides of the SiO$_2$ chip. The hBN flake is transferred on the top of the SiN containing the nanoholes (i.e. the PhC). \textbf{b.} Simulations of the electric field distribution for the cross-sectional view (left panel) and for the top view (right panel) of the unit cell, at the interface between the hBN and fluorophores for the optimized hBN/SiN-PhC. \textbf{c.} Same simulations geometry as in (b) but without the hBN/SiN-PhC. All electric fields are normalized with respect to the incident light. The air holes in the PhC have a pitch of 438 nm and a diameter of 200 nm. The thickness of the PhC is 200 nm and that of the hBN is 66 nm. The color bar for the plots in \textbf{b)} and \textbf{c)} are logarithmic.}
    \label{fig: 2 sim}
\end{figure}

We first performed simulations of the hBN/SiN-PhC to optimize for a high electric field on top of the hBN. The target wavelength was set to 640 nm, which corresponds to the excitation wavelength for ATTO647N fluorophores used during the experiment. Since the 2D hBN/SiN-PhC platform consists of multiple layers, we used RCWA simulations incorporating continuous boundary conditions. A schematic of the layers of one unit cell is illustrated in \autoref{fig: 2 sim}a. The incident light impinges on the structure from the top and thus first encounters the oil, glass, and water layer before reaching the hBN surface. We added oil and water layers to more closely match the microscopy setups, where a 100x oil immersion objective was used for single-molecule imaging. The water layer in the stack represents the buffer solution containing  ATTO647N-ssDNA molecules. The optimized design of the PhC derived from RCWA simulations are 200 nm hole depth, 200 nm hole diameter and 438 nm pitch. We additionally carried out a sensitivity analysis for variations in PhC hole depth and diameter to establish acceptable tolerances during fabrication and hBN exfoliation (see details in SI 
S1).

We aimed for hBN thicknesses under 100 nm to ensure a relatively small the distance between the fluorophores and the PhC, given that this vertical proximity enhances the light-matter coupling needed to achieve brighter emission from the individual molecules. However, thinner exfoliated flakes tend to have smaller lateral dimensions, which limit the area available for imaging. We therefore balanced field enhancement against flake size, targeting hBN thicknesses that provide both sufficiently large flakes ($\geq 500\,\text{µm}^2$) and a simulated field enhancement close to the optimum, which led to a range of 54--82~nm flake thickness.

After optimization, simulations of the hBN/SiN-PhC structure yielded a mean normalized electric field intensity exceeding 38 across the unit-cell area at the hBN–liquid interface (\autoref{fig: 2 sim}b). In contrast, the bare SiN substrate, in the absence of the hBN/SiN-PhC structure, exhibited a mean normalized electric field intensity not exceeding 0.46 at the SiN–liquid interface (\autoref{fig: 2 sim}c). Therefore, the presence of the PhC affords an approximately 82-fold enhancement in the mean normalized electric field intensity relative to the bare SiN substrate. Under TE-polarized (transverse electric) excitation along the y-axis, the electric field enhancement is predominantly localized along the y-axis, with the highest field intensities occurring in the regions between adjacent holes oriented along this direction.
A minor field component is present in the x-direction; however, with a normalized value of 0.013 (see SI 
S2), it can be considered negligible. We note that the scattering observed in the x-component for y-polarized light arises from the properties of the PhC and does not occur in the reference case with only the SiN layer.
For the yz-cross section of the unit cell of the optimized hBN/SiN-PhC we also observe a pattern of the electric field distribution which is highest in the hole of the PhC.

\begin{figure} [H]
    \centering
    \includegraphics[width=\linewidth]{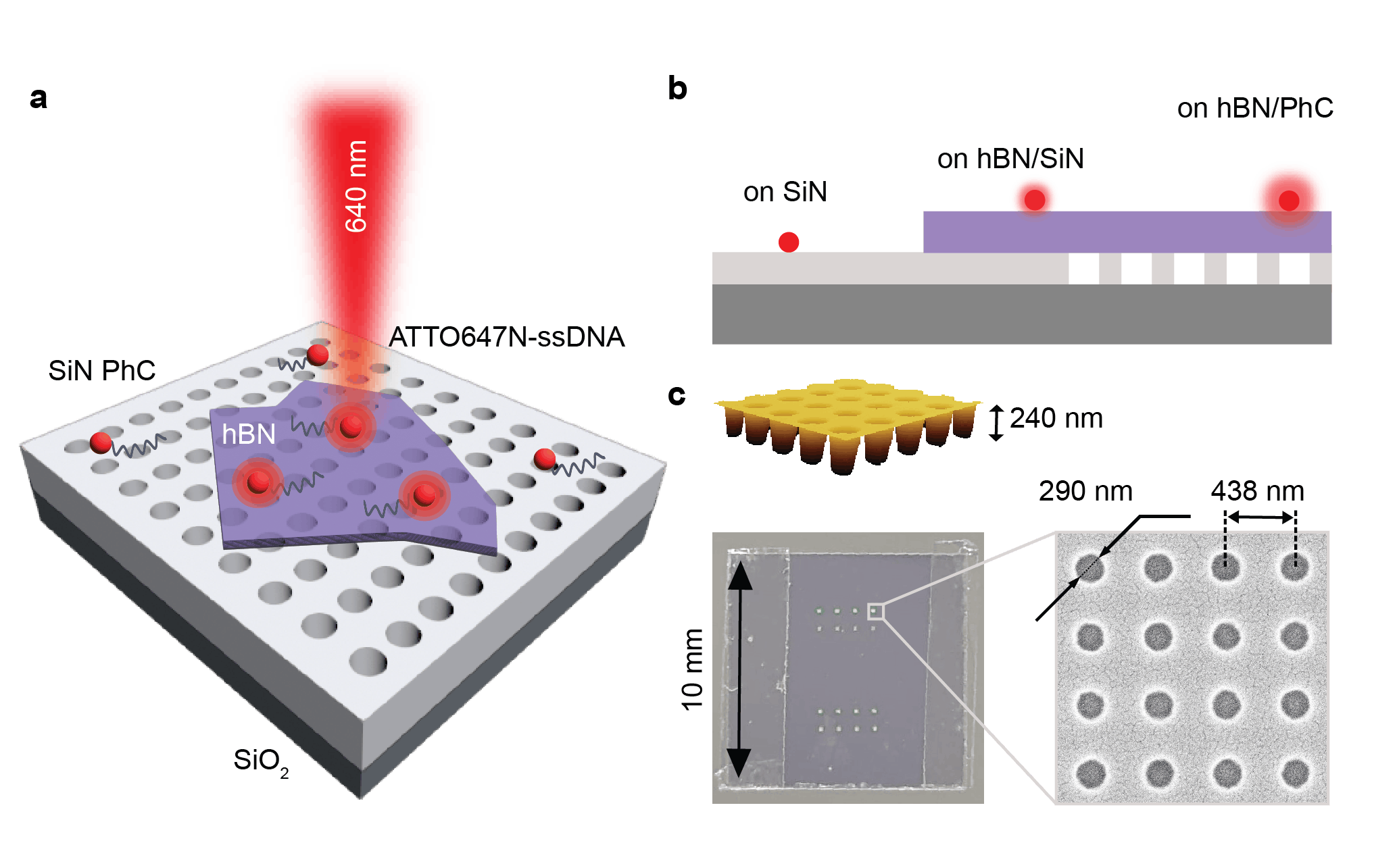}
    \caption{\textbf{a.} Schematic of the fluorescence enhancement of ATTO647N-ssDNA molecules by a hBN/SiN-PhC nanostructure. An hBN flake  is stampled onto SiN(200 nm)/SiO\textsubscript{2}($500\,\text{µm}$)/SiN stack and imaged via 640 nm laser excitation with the ATTO647N-ssDNA on top. \textbf{b.} Side view schematic of the hBN/SiN-PhC structure where the red dots represent the fluorophore labels. The nanostructure is designed to enhance the excitation when the ssDNA is on the hBN/SiN-PhC, compared to the on hBN/SiN or on SiN. \textbf{c.} Upper image: 3D view of an AFM scan of the PhC array with hole depths of 240 nm. Lower left panel: optical image of the SiN chip with arrays of PhCs (visible as small squares). Inset: SEM image of the top view of the experimentally fabricated SiN nanohole array (hole pitch = 438 nm and hole diameter = 290 nm) before hBN transfer.}
    \label{fig: 1 V2}
\end{figure}

To validate the simulation results, a 10 × 10 mm$^2$ chip was fabricated containing PhC arrays on top of it, each with an area of 123 × 123 $\mu$m$^2$. This size was chosen to be three times larger than the smallest available beam spot size used to prevent the light from leaking out. \autoref{fig: 1 V2}a schematically shows the hybrid hBN/SiN-PhC structure for coupling to labelled ssDNA. The structure consists of a nanohole array fabricated on a SiN(200 nm)/SiO\textsubscript{2}($500\,\text{µm}$)/SiN stack. A multilayer hBN flake (purple) is transferred on the top surface by viscoelastic stamping. The detailed fabrication process is described in the Methods, as well as in the SI S3.

The fluorescence signal of the sample containing an hBN flake on top of PhC is characterized using both wide-field and confocal microscopes. A solution of ATTO647N-ssDNA (29 nucleotides) is drop cast on the hBN/SiN-PhC and incubated for 5-10 minutes before imaging to ensure adsorption on the hBN surface. When a fluorophore is located within a region of enhanced electric field intensity generated by the PhC, its excitation rate increases, resulting in a higher initial fluorescence emission rate compared to fluorophores adsorbed onto a surface without a PhC. This effect is schematically illustrated in \autoref{fig: 1 V2}b. We note that the increased excitation rate may also accelerate photobleaching, potentially limiting the overall fluorescence enhancement during prolonged illumination. We compare the enhanced field for three different positions of the fluorophores on the chip: (i) on top of the hBN/SiN-PhC, (ii) on hBN/SiN and (iii) on SiN (i.e. no PhC). While fluorophores emit isotropically \cite{zhang_conversion_2018}, enhanced excitation is generally easier to control compared to enhanced emission since the incident laser has a known polarization direction.

\autoref{fig: 1 V2}c shows the geometrical parameters of the fabricated PhC and their dimensions. The upper image depicts a measured atomic force microscopy (AFM) cross section of the PhC pitch. The fabricated holes yielded deviations from the aimed dimensions (200 nm depth and diameter), with measured hole depths up to 240 nm and diameters ranging from 150 nm to 290 nm. We attribute the lower limit of the measured diameters to AFM tip parachuting.\cite{Kubo2023} Following AFM characterization of PhCs, we therefore adjusted the simulation results to include diameters of 290 nm and hole depths of 240 nm (SI S4). 

After fabrication of the chips, we selected hBN flakes within the required thickness range. We performed AFM imaging and selected 18 flakes with thicknesses of 54–82 nm, which is approximately within ±14 nm of the optimized thickness of 66 nm, as determined from simulations. For this thickness range, the simulations predict up to 18-fold enhancement of the near-field intensity at the ATTO647N excitation wavelength on the hBN/SiN-PhC surface relative to bare SiN. The tolerance to the hBN thickness depending on the measured holes parameters can be found in the SI S4.

\begin{figure}[H]
    \centering
    \includegraphics[width=\linewidth]{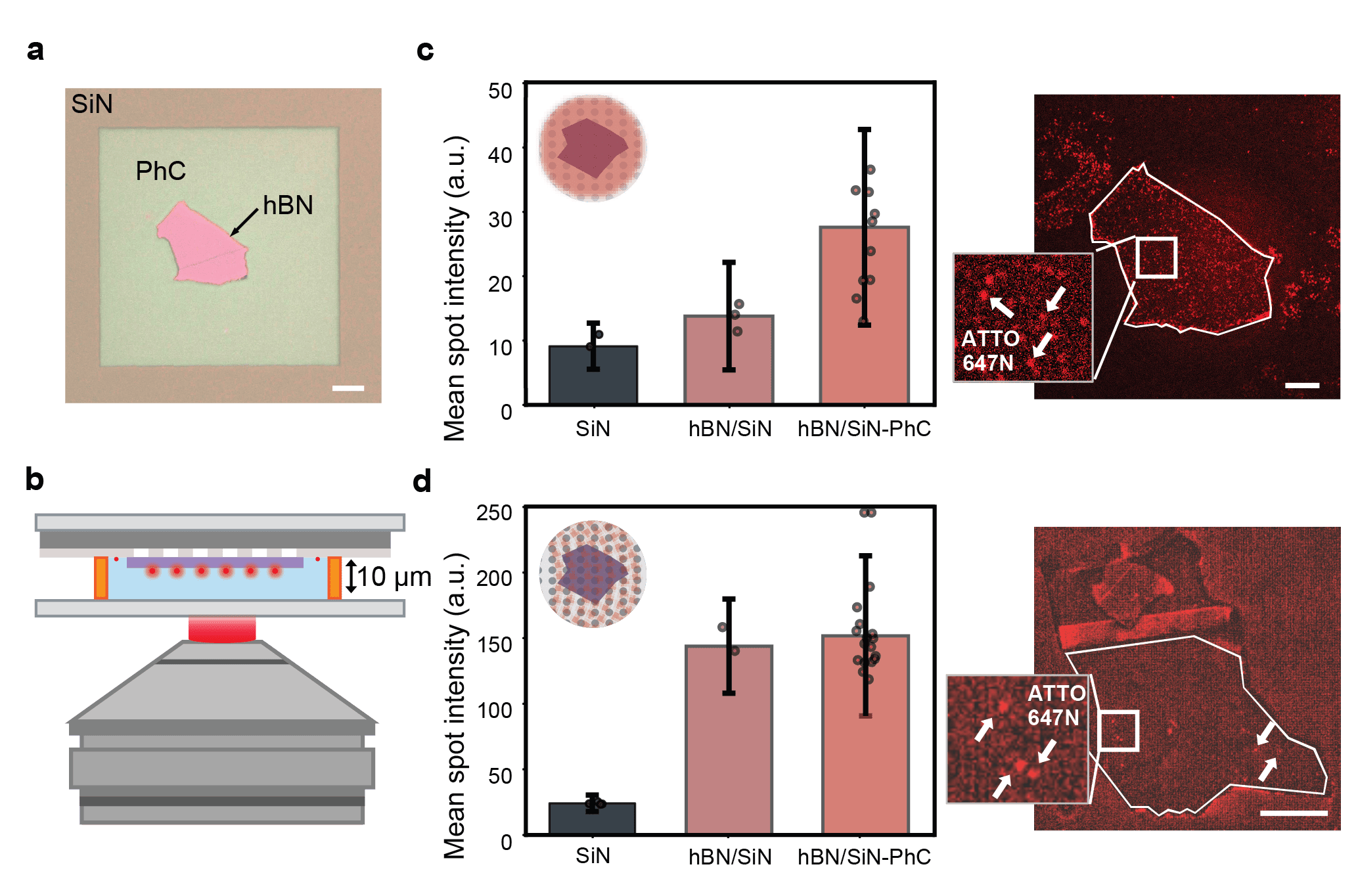}
    \caption{\textbf{a.} Optical image of an hBN flake stamped onto a square PhC array.  \textbf{b.} Schematic of the fluorescence imaging setup. Imaging in both inverted wide-field and upright confocal systems was performed, where the excitation beam passes through the buffer-containing chamber of $10\,\text{µm}$ height, determined by tape spacers between the coverslip and PhC). \textbf{c.} Mean spot intensity from wide-field fluorescence recordings on hBN/SiN-PhC, SiN and hBN/SiN. Data points depict the mean intensities for each video (i.e. the mean of all the molecules per video for each separate flake) and the bar shows the mean intensity over all flakes with the weighted SD (standard deviation, black line). Right panel: representative wide-field fluorescence microscopy image of an hBN flake with individual fluorophores visible (white arrows). The scale bar is $10\,\text{µm}$. \textbf{d.} Mean spot intensity from confocal fluorescence recordings with the data treated in the same way as in panel c. Right panel: representative confocal fluorescence microscopy image of the flake with individual visible fluorophores (white arrows). Scale bar is $10\,\text{µm}$.}
    \label{fig: 3 FL}
\end{figure}

We then deterministically placed hBN flakes onto the PhCs via stamping with a viscoelastic PDMS dome. A represenataive image of the fabricated chip and a PhC arrays with a stamped hBN flake in the center is shown in \autoref{fig: 3 FL}a. Optical images of all others chips with stamped flakes can be found in the SI S5. 

After the hBN/SiN-PhC stack was assembled, an ATTO647N-ssDNA solution in buffer was drop cast on top of the chip. To ensure a defined thickness of the liquid layer, we placed $10\,\text{µm}$ spacers made of thin tape between the chip and the microscope slide in contact with the oil immersion objective (depicted by orange slide bars in \autoref{fig: 3 FL}b).

We measured the fluorescence enhancement of ATTO647N with both epifluorescence microscopy (\autoref{fig: 3 FL}c) and confocal microscopy (\autoref{fig: 3 FL}d). During the measurements, the fluorescence spots exhibit an irreversible decrease in intensity, reaching the same background level that was obtained before adding biomolecules, which indicates bleaching of the fluorophores  (see SI S6) 
\cite{Kaji2011}.
For both microscopy modalities, we detect an appreciable fluorescence enhancement when the ssDNA is positioned on top of hBN/SiN-PhC. Under laser illumination, single fluorophores were clearly visible, as shown in the insets in \autoref{fig: 3 FL}c-d. Interestingly, even without the PhC, the signal of ATTO647N on top of hBN/SiN was already improved in comparison with bare SiN. This can be explained by the generation of constructive interference in an optical Fabry-P\'erot cavity defined by the hBN thickness \cite{Orekhova2026}. Thus, the fluorescence signal can in part be increased by imaging the biomolecules on top of the hBN/SiN structure in a refractive-index-mismatched medium.

We additionally find that the PhC background exhibits non-negligible fluorescence. To account for this, the background fluorescence within regions without fluorophores was measured and subtracted from the detected signal (see Methods and SI S7). 
For the analysis, we furthermore excluded the edges of the hBN flakes due preferential binding of multiple fluorophores in these regions. 

Under epifluorescence microscopy, we obtained on average a 3-fold enhancement of the fluorescence on top of hBN/SiN-PhC in comparison to bare SiN, with individual flakes reaching up to 4-fold enhancement. 
On the other hand, in confocal microscopy, which localizes the excitation and detection in a diffraction limited spot and generates higher local excitation intensities, the fluorescence intensity on the hBN/SiN-PhC platform was on average 6 times higher with up to 10 times fluorescence enhancement for individual flakes.

For the measured flakes, we attribute the variaiblity of the fluorescence intensities within different flakes (quantified through the standard deviation error bars) to the position of the fluorophores relative to the PhC pitch (see SI S8). 
Similar position-dependent intensity variations were previously reported for quantum dots on PhCs\cite{Xiong2022}. 

In contrast to the simulations, the enhancement dependence on the hBN thickness across the measured flakes is not equally pronounced (flake thicknesses are listed in SI S9). 
We attribute this mainly to the stronger sensitivity of the resonance to the hole geometry (i.e. depth and diameter). As seen in SI S1, 
deviations of only a few nanometres in hole depth or diameter shift the optimal hBN thickness, such that variations in the fabricated holes between arrays can mask the predicted thickness trend. In addition, the intensity spread within each flake, caused by the varying position of the molecules relative to the holes, makes the weak thickness dependence more challenging to resolve.

\section*{Conclusion}
In this work, we demonstrate a hybrid hBN/SiN-PhC platform for fluorescence enhancement of individual biomolecules in aqueous buffer. Using RCWA simulations, we optimize the hole pitch, hole diameter and hBN thickness to maximize the excitation field at the hBN surface, with the ideal design predicting an 82-fold increase in mean field intensity relative to bare SiN. Adjusting the simulations to the measured geometry of the fabricated PhC reduces this prediction to 18-fold. Experimentally, ATTO647N-ssDNA molecules adsorbed on the hBN exhibit a 3-fold mean fluorescence enhancement in wide-field microscopy and a 6-fold enhancement in confocal microscopy, reaching up to 10-fold enhancements on individual flakes, which is comparable to previous reports on single-molecule imaging on latex microsphere-based PhCs and tantalum pentoxide PhCs. \cite{Kaji2011, Liu2024}

While hBN has previously been combined with photonic structures to enhance emission from its intrinsic defects \cite{Sortino2024,froch_coupling_2020} or patterned into metasurfaces, \cite{Kuhner2023,Wang2026} our approach uses it as a non-quenching, atomically flat surface for the direct visualization of individual biomolecules. In this hybrid nanostructure, the PhC slab enhances the excitation across its entire patterned area, while the hBN keeps molecules at a well-defined height above its surface without restricting their lateral mobility. Matching the fabricated hole geometry more closely to the design should bring the enhancement closer to the simulated optimum, making this platform a promising basis for parallel, real-time studies of single-molecule dynamics and interactions under physiological conditions.

\edef\savedsecnumdepth{\number\value{secnumdepth}}
\setcounter{secnumdepth}{-1}
\section*{Methods}

\subsection{hBN preparation, characterization and deposition}
\label{sec:Meth-hBN}

hBN bulk crystals were gifted by the National Institute of Material Science (Japan). First, hBN flakes were prepared via direct exfoliation using 3M Magic Tape. 
All flakes used during the experiments were directly exfoliated onto Si/SiO$_2$ chips and characterized by AFM. Nanosurf Nanite AFM with CONTR-50 or NCLR tips (NanoandMore) were used. Flakes with appropriate thickness were stamped from the Si/SiO$_2$ chip to the PhC. 
The SiN chips were oxygen plasma cleaned for 20 s directly before stamping to increase hBN adhesion (0.16 mbar, 100 W). Stamping was performed using a PDMS dome with freshly prepared PPC film (viscoelastic stamping). During stamping temperature was raised up to 60 $^{\circ}$C.

\subsection{Fluorescence measurements}
\label{sec:Meth-measuremnts}

Wide-field fluorescence measurements were performed with a Nikon inverted microscope (Nikon Instruments, Eclipse Ti2) with 100x oil objective (NA 1.49, Nikon Instruments, Apo SR TIRF x100, $0.064\,\text{µm}$ per pixel). All samples were imaged using 640~nm laser with 50~mW power and 200~ms exposure time. A bandpass emission filter (660 - 690 nm) and sCMOS camera (Prime BSI Express, Teledyne) were used for collection.
For all the flakes, initial fluorescence videos in buffer without ATTO647N-ssDNA were recorded first. Afterwards, 50-100~pM of ATTO647N-ssDNA (5’-ATTO647N-CGGCAAAATCCCTTTAGGG
GTGGTTCCGA-3’, Merck, Sigma Aldrich) in TAE 10 mM MgCl$_2$ was deposited on the PhCs and measured. In most of the measurements, ATTO647N-ssDNA required 5-10 minutes incubation time for surface adsoprtion. 

Confocal fluorescence data were recorded using a Dragonfly 200 upright spinning disk confocal microscope (Andor) with 640 nm excitation wavelength. Data of all the flakes was measured using 150 ms exposure and 30\% laser power with the 100x objective (NA 1.35 SR HP Plan Apo Nikon, $0.12\,\text{µm}$ per pixel). 

\subsection{Fluorescence data analysis}
\label{sec:Meth-fl-data-analysis}

Data analysis of fluorescence videos was made using Fiji and TrackMate plugin. Final intensity of the spots was calculated after rolling ball background correction by subtraction of the mean background fluorescence from the original spot intensity. Finally, spots with corrected intensity were also afterwards filtered using the local-background significance threshold of 
\[
I_{\mathrm{corr},i}
>
3\,SE_{\mathrm{BG},i}
=
3\frac{\sigma_{\mathrm{BG},i}}{\sqrt{N_{\mathrm{BG},i}}}
\]

\subsection{Fabrication of PhCs}
\label{sec:Meth-fabrication}

First, we deposited a 200 nm-thick layer of silicon nitride using low-pressure chemical vapor deposition (LPCVD) on a 100 mm fused silica wafer, resulting in a SiN layer with a tensile pre-stress of approximately 730 MPa.
The wafer is subsequently diced into $10 \times 10$ mm² chips. A positive-tone electron beam resist (ARP-13) is then spin-coated at 2000 rpm to achieve a thickness of 550 nm, followed by a baking step at 155$^{\circ}$C for 3 min. To enhance the electrical conductivity during electron beam lithography, the sample is coated with a 60 nm-thick conductive polymer layer (Elektra 92), also spin-coated at 2000 rpm and baked at 90$^{\circ}$C for 2 min.
Electron beam patterning is performed using a Raith EBPG-5200 system with an exposure dose of 370 \si{\mu C/cm^2}. After exposure, the Elektra 92 layer is removed by rinsing with deionized water. Development of the resist is carried out in pentyl acetate for 60 seconds, followed by immersion in a 1:1 mixture of MIBK and IPA for an additional 60 seconds.
The resulting resist pattern serves as a mask for transferring the PhC design into the silicon nitride layer via directional inductively coupled plasma (ICP) etching. The etch is conducted for 250 seconds using \ch{CHF3} as the process gas. Finally, the remaining resist is stripped using N,N-dimethylformamide (DMF) at 80$^{\circ}$C for 10 minutes.

\subsection{PhC characterization}
\label{sec:Meth_charact}

PhC hole pitch and holes depth were characterized using SEM and AFM. For SEM (JSM-6010LA, JEOL Ltd., Tokyo, Japan) prior to imaging, the chip was coated with a thin layer of gold via sputtering to improve conductivity and image quality. Images were acquired at an accelerating voltage of 10 kV. AFM characterization was made using Bruker Fastscan AFM with FastScan-B tips.

\begin{acknowledgement}

S.C. and D.O. acknowledge funding from the European Union’s Horizon 2020 research and innovation program (ERC StG, SIMPHONICS, Project No. 101041486). All authors acknowledge K. Watanabe and T. Taniguchi from the National Institute of Materials Science (NIMS) for the bulk hBN crystals.

\end{acknowledgement}

\begin{suppinfo}

The Supporting Information is available free of charge. It includes the RCWA simulation sweep over hBN thickness, PhC cavity depth and diameter; Fabrication process steps; RCWA simulations for the E$_x$ normalized field for the ideal structure; RCWA simulation adjustment for experimental values of PhC hole depth and diameter; Optical and fluorescence images of the hBN flakes stamped on top of the PhC; Fluorescence data analysis pipeline; Fluorescence intensity of all the flakes separately; Table of the hBN thicknesses tested.

\end{suppinfo}
\bibliography{achemso-demo}

\clearpage





\begingroup

\graphicspath{{Figures_SI/}}

\setcounter{section}{0}
\setcounter{subsection}{0}
\setcounter{figure}{0}
\setcounter{table}{0}
\setcounter{equation}{0}

\setcounter{secnumdepth}{2}

\renewcommand{\thesection}{S\arabic{section}}
\renewcommand{\thesubsection}{\thesection.\arabic{subsection}}
\renewcommand{\thefigure}{S\arabic{figure}}
\renewcommand{\thetable}{S\arabic{table}}
\renewcommand{\theequation}{S\arabic{equation}}

\renewcommand{\theHsection}{SI.\arabic{section}}
\renewcommand{\theHsubsection}{SI.\arabic{section}.\arabic{subsection}}
\renewcommand{\theHfigure}{SI.\arabic{figure}}
\renewcommand{\theHtable}{SI.\arabic{table}}
\renewcommand{\theHequation}{SI.\arabic{equation}}



\begin{center}
    {\LARGE\textbf{Supporting Information}}\\[1.5em]
    {\Large\textbf{Enhanced Fluorescence using 2D hBN-Photonic Crystals for Single-Molecule Detection}}\\[2em]

    Isabelle Block\textsuperscript{1,$\dagger$},
    Daria Orekhova\textsuperscript{1,$\dagger$},
    Lucas Norder\textsuperscript{1,$\dagger$},
    Kenji Watanabe\textsuperscript{2},
    Takashi Taniguchi\textsuperscript{2},
    Richard A.Norte \textsuperscript{1,*},
    Sabina Caneva\textsuperscript{1,*}\\[1.5em]

    \textsuperscript{1}Department of Precision and Microsystems Engineering,
    Delft University of Technology, Mekelweg 2, 2628 CD Delft, The Netherlands\\[0.75em]

    \textsuperscript{2}National Institute for Materials Science,
    1-1 Namiki, Tsukuba, Ibaraki 305-0044, Japan\\[0.75em]
    
    \textsuperscript{$\dagger$}These authors contributed equally to this work\\[1em]

    \textsuperscript{*}E-mail:\href{mailto:r.a.norte@tudelft.nl}{r.a.norte@tudelft.nl}, \href{mailto:s.caneva@tudelft.nl}{s.caneva@tudelft.nl}
\end{center}

\section{RCWA simulation sweeps}
\label{sec:SI-simulations}

\begin{figure}[H]
    \centering
    \includegraphics[width=1\linewidth]{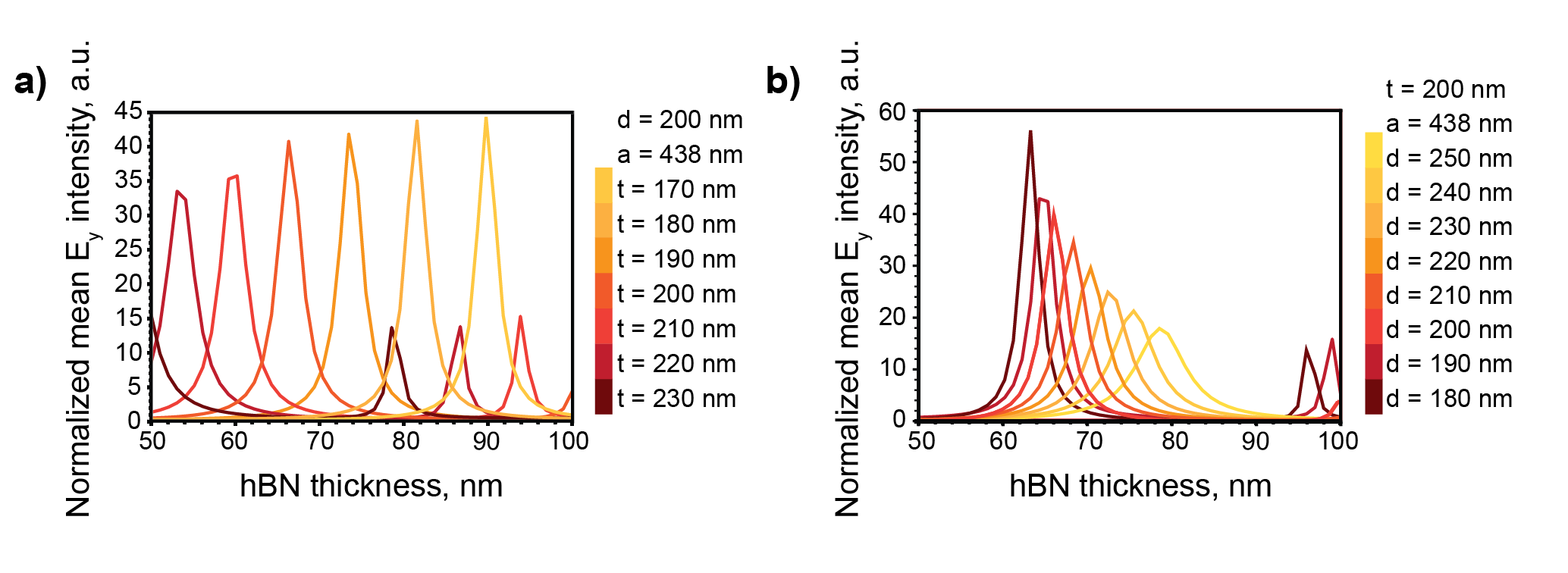}
    \caption{RCWA simulation for the normalized mean E$_y$ intensity as a function of hBN thickness, changing \textbf{a)} hole depth t, at constant pitch, a, and hole diameter, d. Similar simulations as a function of hBN thickness, changing \textbf{b)} hole diameter, d, at constant pitch, a, and hole depth t.}
    \label{fig:fab}
\end{figure}

\section{Simulations of the electric field E$_x$ distribution}
\label{sec:SI-ideal_ex_sim}
\begin{figure}[H]
    \centering
    \includegraphics[width=0.8\linewidth]{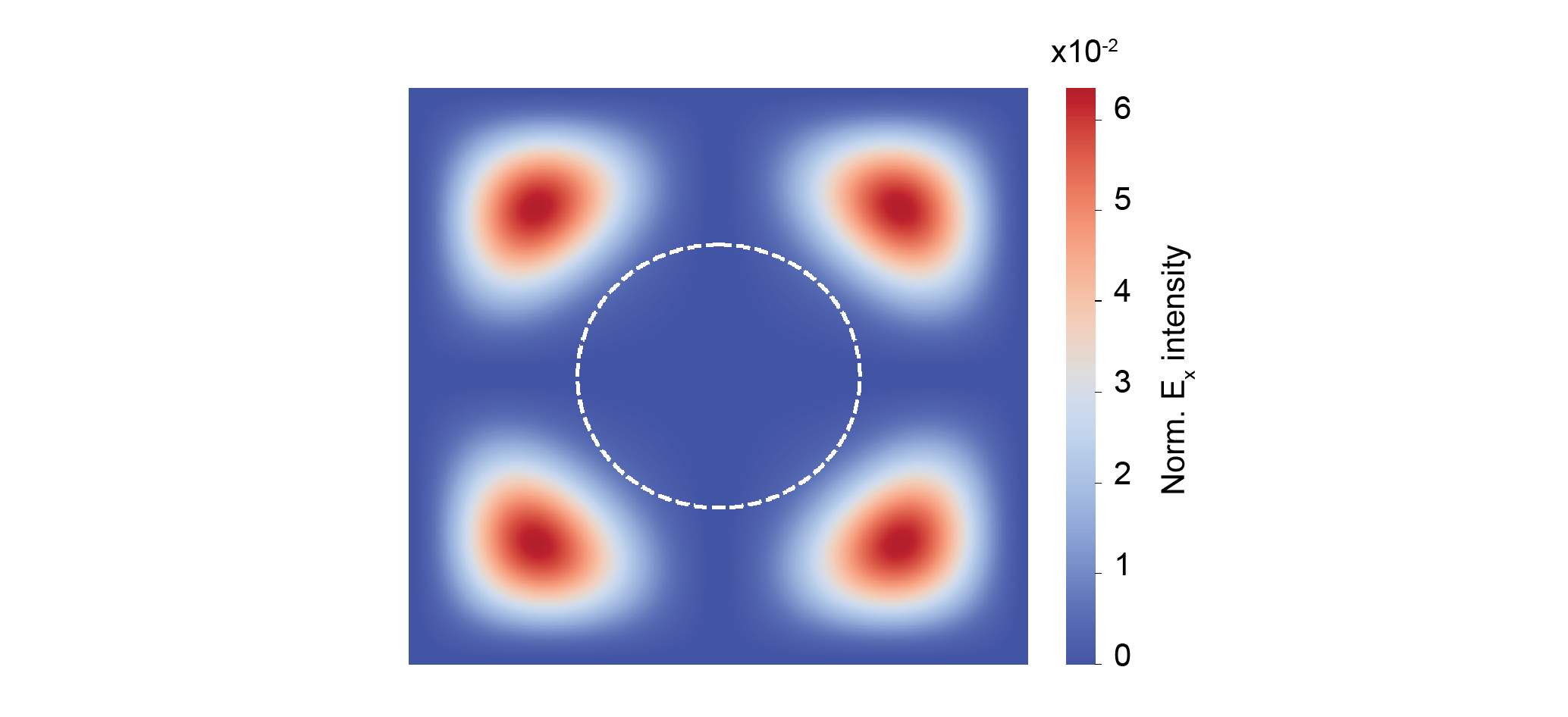}
    \caption{Top view simulation of the electric field E$_x$ distribution at the interface between the hBN and
fluorophores for the optimzed hBN/SiN-PhC (d = 200 nm, t = 200 nm, a = 438 nm).}
    \label{fig:Ex}
\end{figure}

\section{Illustration of the PhC fabrication process}
\label{sec:SI-fabrication}

\begin{figure}[H]
    \centering
    \includegraphics[width=0.8\linewidth]{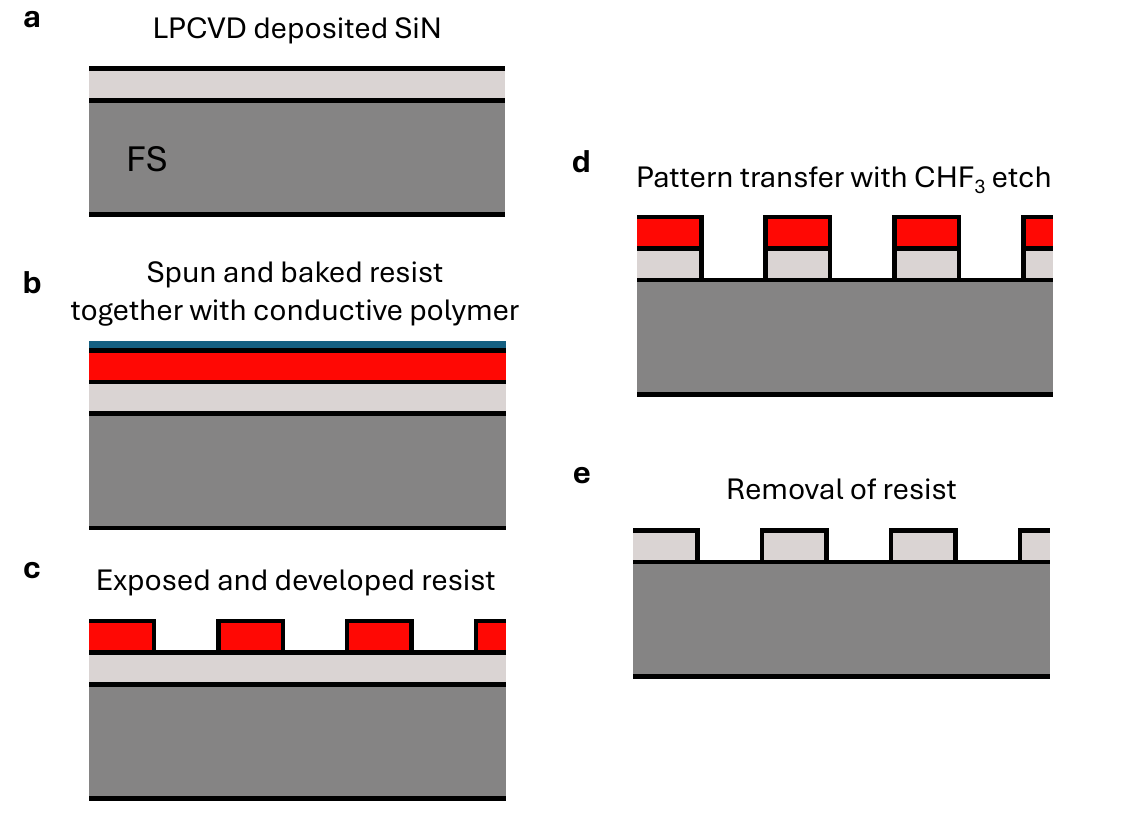}
    \caption{Schematic overview of the fabrication steps of the PhC. \textbf{a)} Deposition of SiN (light gray) on a fused silica (FS) wafer using low-pressure chemical vapor deposition (LPCVD). \textbf{b)} Spincoating of e-beam resist (red) and conductive polymer (black). \textbf{c)} E-beam lithography and development of the resist mask. \textbf{d)} Pattern transfer by CHF$_3$ plasma etch. \textbf{e)} Resist removal.}
    \label{fig:fab}
\end{figure}

\section{Experimental PhC parameters and simulation adjustment}
\label{sec:SI-AFM-sim-adjustment}

\begin{figure}[H]
    \centering
    \includegraphics[width=0.8\linewidth]{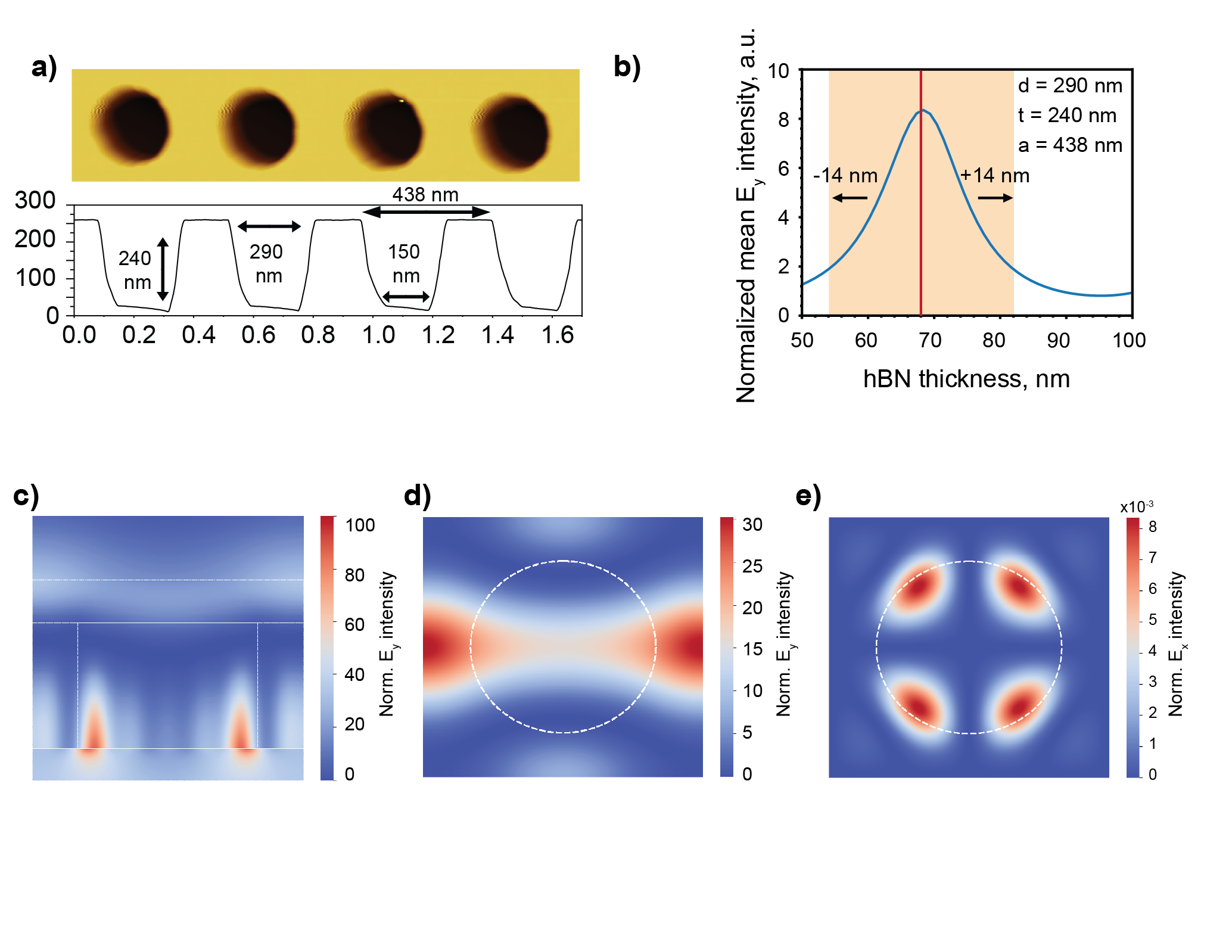}
    \caption{\textbf{a)} AFM image (top) and height profile (bottom) of the PhC with marked measured values of depth, t, lower and upper diameter, d, and pitch length, a. \textbf{b)} RCWA simulations adjustments for a hole depth of 240 nm, pitch of 438 nm and hole diameter of 290 nm. \textbf{c)} Simulations of the electric field E$_y$ distribution for the side- view of the fabricated hBN/SiN-PhC. \textbf{d)} Top-view simulation of electric field E$_y$ distribution, at the interface between the hBN and fluorophores for the fabricated hBN/SiN-PhC. \textbf{e)} Top-view simulation of the electric field E$_x$ distribution at the interface between the hBN and fluorophores for the fabricated hBN/SiN-PhC.}
    \label{fig:fab}
\end{figure}

\section{Optical images of a PhC chip with transferred hBN flakes}
\label{sec:SI-optical_image}

The optical image of one of the PhC chips with transferred hBN flakes can be seen in Figure \ref{fig:SI-optical-image} below. 

\begin{figure}[H]
    \centering
    \includegraphics[width=0.8\linewidth]{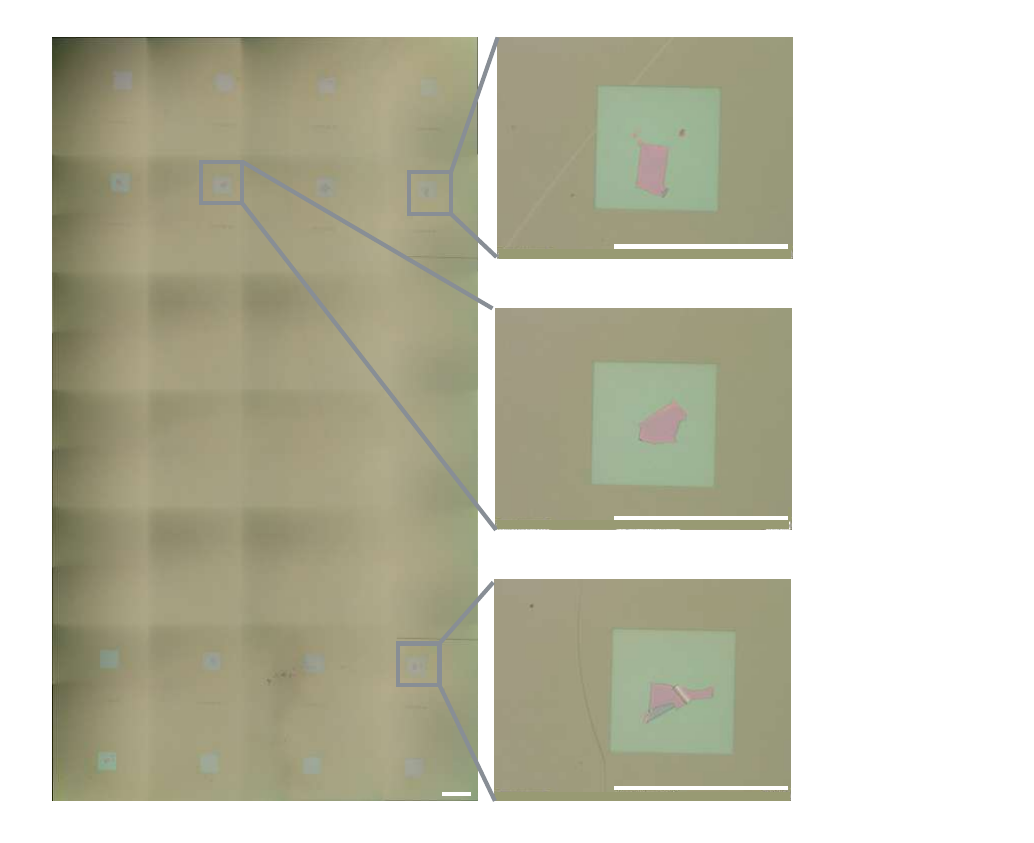}
    \caption{Optically stitched image of the chip containing 16 PhC regions with hBN flakes after stamping. Scale bars on all images are 200 $\mu$m.}
    \label{fig:SI-optical-image}
\end{figure}

\section{Fluorescence images of PhC with ATTO647N-ssDNA over time}
\label{sec:SI-fluorescence-image}
\begin{figure}[H]
    \centering
    \includegraphics[width=0.8\linewidth]{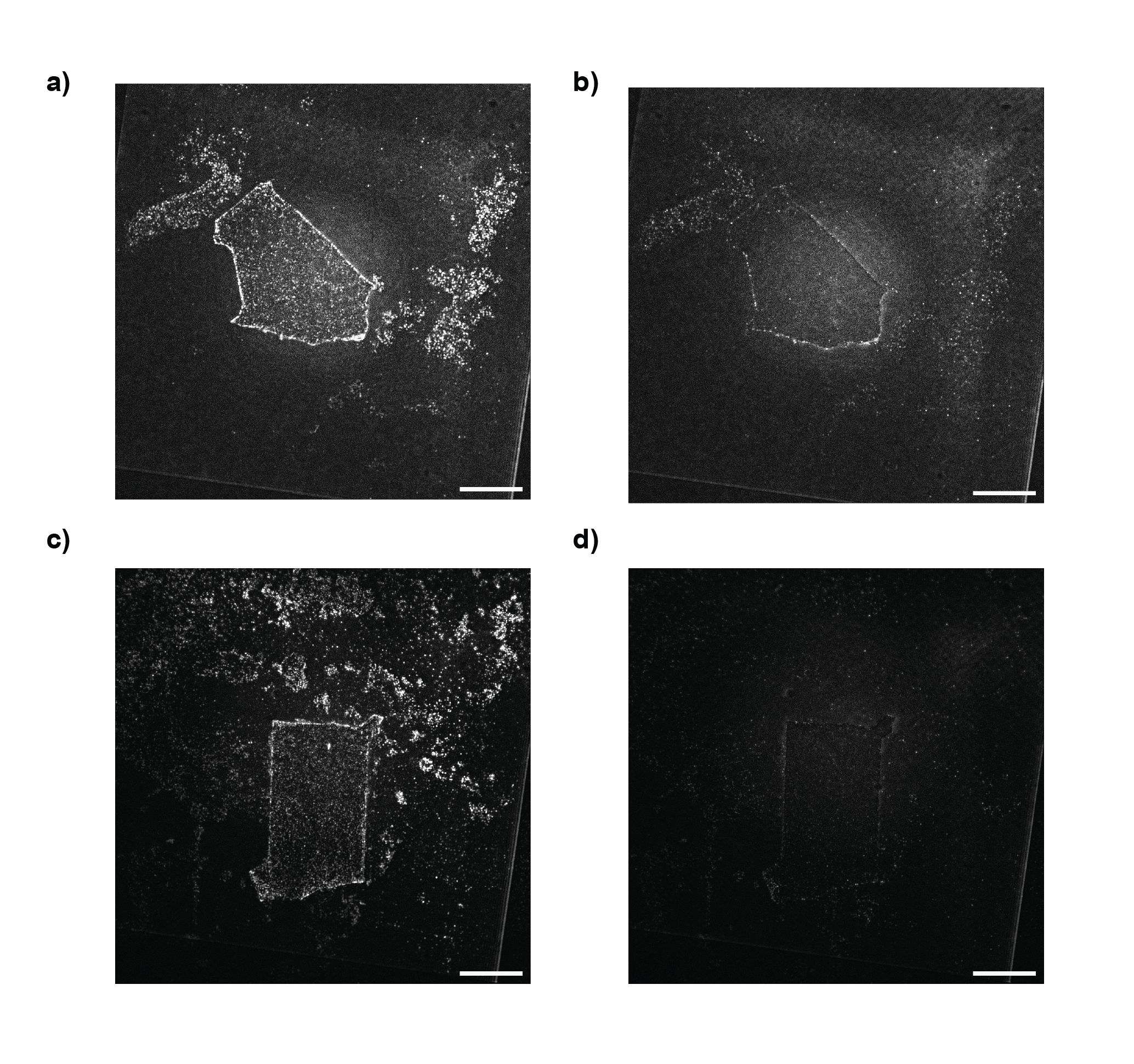}
    \caption{Wide-field fluorescence microscopy images of two representative hBN flakes with adsorbed ssDNA. \textbf{a, b)} Flakes 1 and 2 on top of a PhC as soon as ATTO647N-ssDNA was adsorbed and \textbf{c,d} after around 10 s, showing fluorophore photobleaching. The scale bar for all the images is 20 $\mu$m.}
    \label{fig:SI-fluorescence-image}
\end{figure}

\section{PhC fluorescence under 640 nm excitation and data analysis pipeline}
\label{sec:SI-data_analysis}
The PhC inherently has non-negligible background fluorescence (Figure \ref{fig:analysis} a) which affects the detection of single molecules. After applying a rolling ball background correction (radius of 25 pixels), we did not achieve full uniformity in the region of interest (wide-field measured area of 132 x 132 $\mu\mathrm{m}^2$)  (Figure \ref{fig:analysis} b). 
In order to exclude background influence on the fluorophore intensity, for each spot we calculated and substracted the local mean background from the original spot intensity. Thus, in Figure \ref{fig:analysis}c, the solid circle shows the location of the spot (radius, r = 250 nm) and the background inner (radius, r = 300 nm) and outer (r = 600 nm) borders are determined by the dashed circles. By systematically testing different radii of the background area in the 400-700 nm range (Figure \ref{fig:analysis}d), we found minimal differences between them after substraction. Thus, for all the datasets, the background area of r = 600 nm was chosen.   

\begin{figure}[H]
    \centering
    \includegraphics[width=0.8\linewidth]{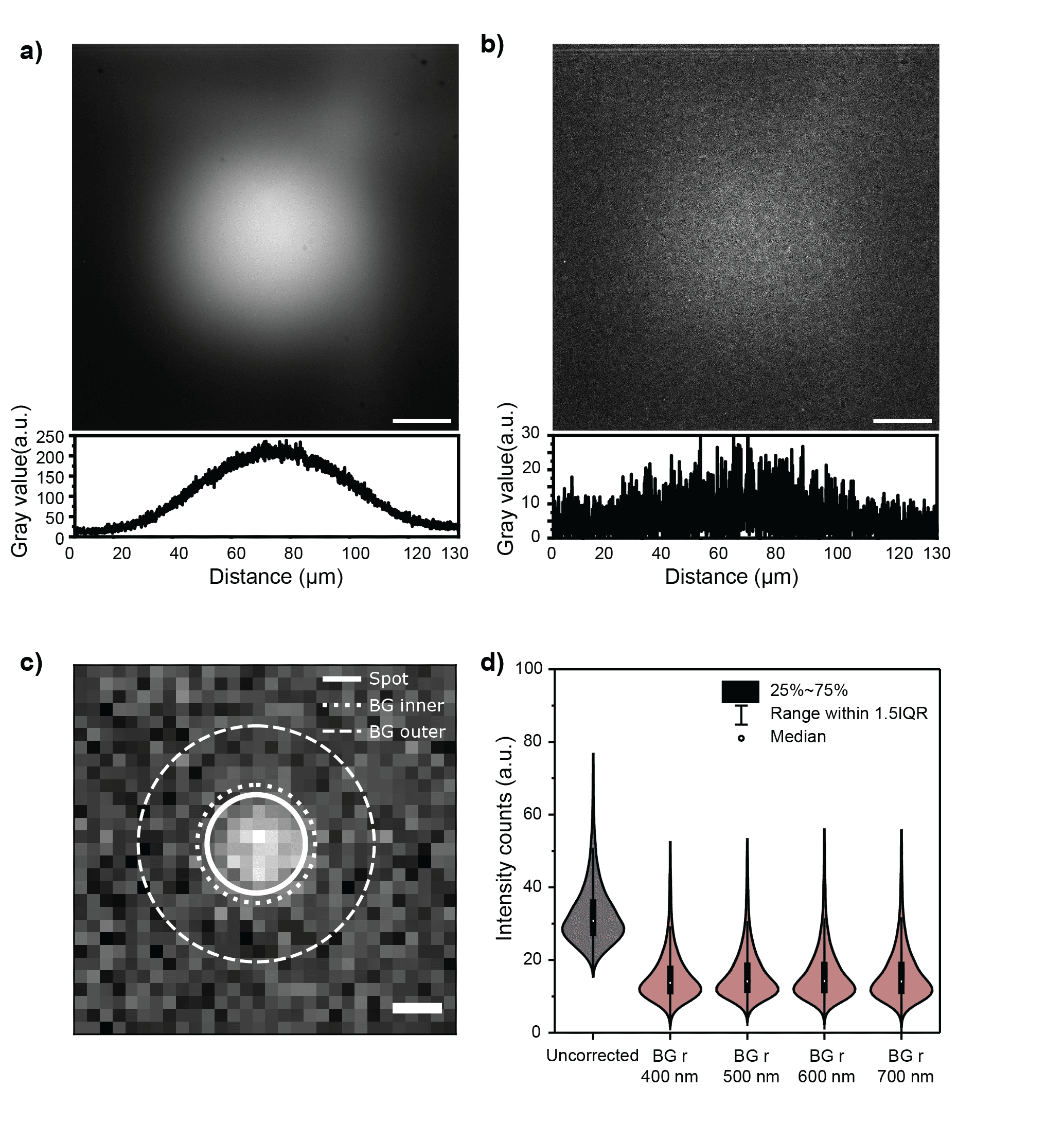}
    \caption{PhC autofluorescence and background substraction. \textbf{a)} Top: Fluorescence image of the PhC in buffer without hBN. Bottom: corresponding intensity profile. Scale bar is 20 $\mu$m. \textbf{b)} Top: Fluorescence image of the PhC in buffer without hBN. Bottom: corresponding intensity profile under after rolling ball background correction. Scale bar is 20 $\mu$m. \textbf{c)} Single-moleulce emission spot detected via Trackmate (solid white circle), background (BG) inner and outer borders for mean background calculation. Scale bar is 250 nm. \textbf{d)} Fluorescence intensity (a.u.) of the emission spots before (grey) and after (red) local background substraction using different background radii.}
    \label{fig:analysis}
\end{figure}

\section{Fluorescence intensity comparison across all hBN/SiN-PhC chips tested}
\label{sec:SI-intensity_all_flakes}

\begin{figure}[H]
    \centering
    \includegraphics[width=0.8\linewidth]{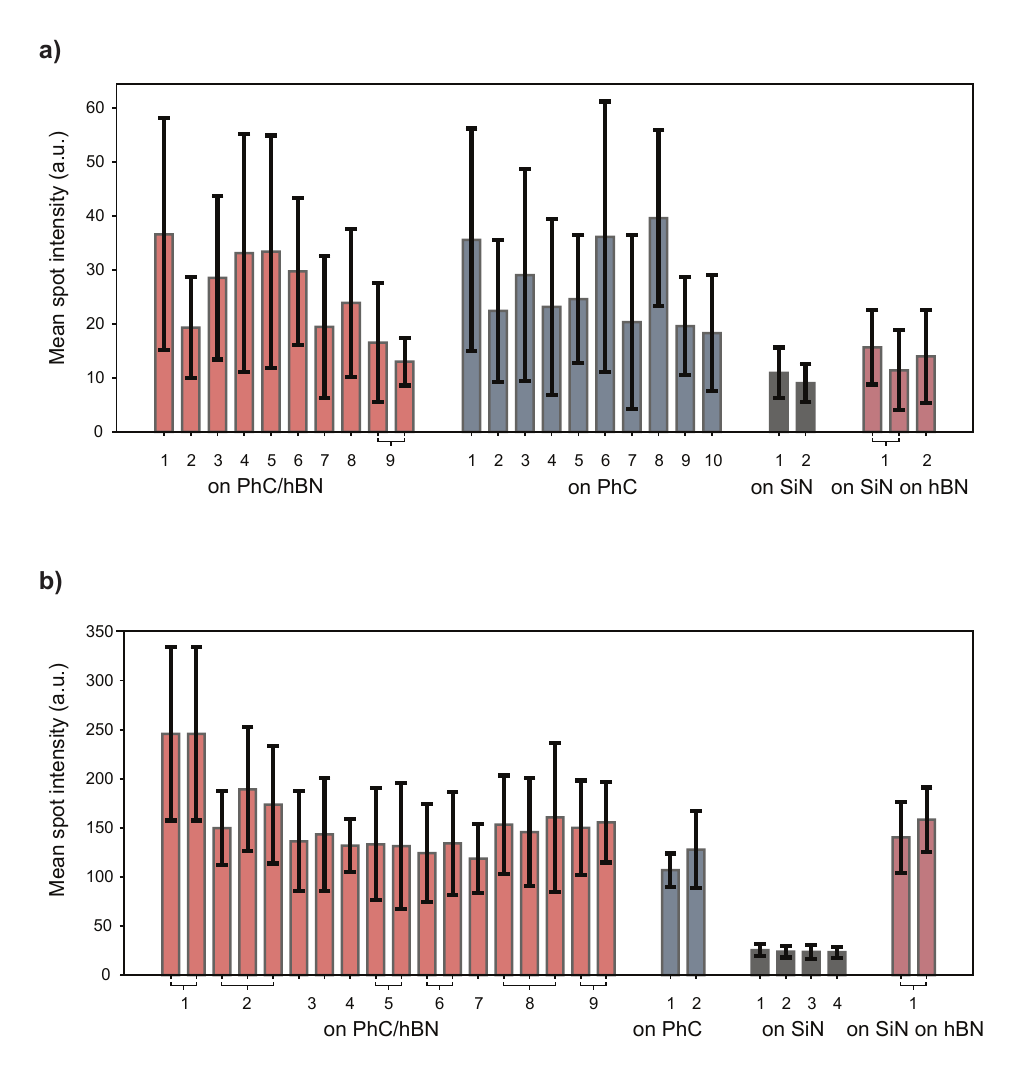}
    \caption{Mean spot intensity for all tested flakes. \textbf{a)} Wide-field fluorescence dataset. Fluorophore intensities and their SD (error bar) for four different positions: on PhC/hBN, on PhC, on SiN and on hBN deposited directly into SiN.  \textbf{b)} Similar dataset acquired with a confocal fluorescence microscope. The brackets underneath individual sample numbers indicate that several recordings of different areas was made for the same flake (denoted by the number of bars per sample).}
    \label{fig:SI-intensity_all_flakes}
\end{figure}

\section{hBN flakes thicknesses tested}
\label{sec:SI-thicknesses}

\begin{table}[H]
    \centering
    \label{tab:thickness}
    \begin{tabular}{|p{8cm}|p{4cm}|}
        \hline
        \textbf{Flake number in Figure \ref{fig:SI-intensity_all_flakes} a} & \textbf{hBN thickness, nm} \\ \hline
        Wide-Field, on PhC/hBN, 1 &  66 nm\\ \hline
        Wide-Field, on PhC/hBN, 2 &  66 nm\\ \hline
        Wide-Field, on PhC/hBN, 3 &  64 nm\\ \hline
        Wide-Field, on PhC/hBN, 4 &  68 nm\\ \hline
        Wide-Field, on PhC/hBN, 5 &  66 nm\\ \hline
        Wide-Field, on PhC/hBN, 6 &  66 nm\\ \hline
        Wide-Field, on PhC/hBN, 7 &  64 nm\\ \hline
        Wide-Field, on PhC/hBN, 8 &  62 nm\\ \hline
        Wide-Field, on PhC/hBN, 9 &  62 nm\\ \hline
        Wide-field, on SiN/hBN, 1 &  62 nm\\ \hline

        \textbf{Flake number in Figure \ref{fig:SI-intensity_all_flakes} b} & \textbf{hBN thickness, nm} \\ \hline
        Confocal, on PhC/hBN, 1 &  54 nm\\ \hline
        Confocal, on PhC/hBN, 2 &  77 nm\\ \hline
        Confocal, on PhC/hBN, 3 &  82 nm\\ \hline
        Confocal, on PhC/hBN, 4 &  75 nm\\ \hline
        Confocal, on PhC/hBN, 5 &  93 nm\\ \hline
        Confocal, on PhC/hBN, 6 &  74 nm\\ \hline
        Confocal, on PhC/hBN, 7 &  75 nm\\ \hline
        Confocal, on PhC/hBN, 8 &  75 nm\\ \hline
        Confocal, on PhC/hBN, 9 &  80 nm\\ \hline
        Confocal, on SiN/hBN, 1 &  80 nm\\ \hline
        
    \end{tabular}
    \caption{Table containing all the tested flakes thicknesses measured with AFM.}
\end{table}

\endgroup

\end{document}